\documentclass[aip,amsmath,amssymb,reprint]{revtex4-1}

\usepackage{graphicx}
\usepackage{dcolumn}
\usepackage{bm}

\usepackage[utf8]{inputenc}
\usepackage[T1]{fontenc}
\usepackage{mathptmx}
\usepackage{etoolbox}
\usepackage{placeins}
\usepackage{xcolor}
\usepackage{hyperref}
\hypersetup{hidelinks}

\makeatletter
\def\@email#1#2{%
 \endgroup
 \patchcmd{\titleblock@produce}
  {\frontmatter@RRAPformat}
  {\frontmatter@RRAPformat{\produce@RRAP{*#1\href{mailto:#2}{#2}}}\frontmatter@RRAPformat}
  {}{}
}%
\makeatother
\begin{document}

\preprint{AIP/123-QED}

\title{Edge waves over general bathymetries: Invariant imbedding and singular-endpoint Wentzel--Kramers--Brillouin analysis}

\author{Kihong Kim*}%
\email{khkim@ajou.ac.kr}
\affiliation{Department of Physics, Ajou University, Suwon 16499, Korea}%
\affiliation{School of Physics, Korea Institute for Advanced Study, Seoul 02455, Korea}


\begin{abstract}
We develop an invariant imbedding formulation for edge waves propagating
along a straight shoreline over a general one-dimensional bathymetry.
The shallow water wave equation is transformed into a first-order
Riccati equation, for which the regular shoreline asymptotics provide a
natural initial condition. Matching to the exponentially decaying
solution over a uniform offshore shelf yields a scalar eigenvalue
condition. For higher-order modes, an equivalent first-order linear
system avoids the poles of the Riccati variable at the nodes of the
eigenfunctions. The formulation is validated against exact or
analytical results for plane, concave exponential, and convex
exponential beaches. Excellent agreement is obtained, with deviations
near the shelf cutoff arising when the analytical reference problem has
a different offshore continuation.
We then investigate power-law beaches,
$h(x)\propto x^\alpha$, with $0<\alpha<2$. A self-similar large-$K$
limit gives
$\Omega_n\sim\eta_n K^{2-\alpha}$, where $\eta_n$ is the $n$th
eigenvalue of the corresponding scaled half-line problem. A
Wentzel--Kramers--Brillouin analysis adapted to the singular shoreline
yields the exponent-dependent endpoint phase correction
$1/[2(2-\alpha)]$ and provides analytical estimates of $\eta_n$ that
agree closely with the numerical large-$K$ limits, with increasing
accuracy for higher modes. The outer turning point scales as $K^{-1}$,
quantifying the stronger offshore localization of convex profiles and
the broader modal structures supported by concave profiles. Finally, an
S-shaped hyperbolic-tangent bathymetry illustrates a crossover from
local shoreline control of the spectrum at large $K$ to sensitivity to
the full bathymetric profile at smaller $K$, demonstrating the
applicability of the formulation beyond analytically tractable and
self-similar beaches.
\end{abstract}

\maketitle

\section{Introduction}
\label{sec:introduction}

Edge waves are surface gravity waves trapped near a shoreline and
propagating parallel to it.\cite{Ursell1952,Johnson2007} Their offshore
confinement arises from the cross-shore variation of the water depth,
which acts as a natural waveguide and supports discrete families of
modes with characteristic dispersion relations and cross-shore
structures.\cite{HuntleyBowen1973,HuntleyGuzaThornton1981,Johnson2007}
Edge waves constitute an important component of near-shore infragravity
motion and resonant surf-beat responses.\cite{BowenGuza1978,HuntleyGuzaThornton1981,Johnson2007}
They have also been associated with spatial variations in wave run-up,
rhythmic bars, beach cusps, and the organization of wave-induced
currents and sediment transport.\cite{BowenInman1971,GuzaInman1975,Sallenger1979}
Because their spectra and spatial structures depend sensitively on the
bathymetry,\cite{HolmanBowen1979,KirbyDalrympleLiu1981,OltmanShayHowd1993}
determining their dispersion relations and eigenfunctions over general
depth profiles remains a fundamental problem in coastal wave theory.

The classical analytical theory is most fully developed for a plane
beach. Stokes\cite{Stokes1846} obtained the fundamental trapped-wave
solution, Eckart\cite{Eckart1951} derived the corresponding modal
spectrum within the shallow water approximation, and
Ursell\cite{Ursell1952} obtained the complete family of modes in full
linear water wave theory. Closed-form shallow water solutions have also
been obtained for a limited number of specially chosen bathymetries,
including concave and convex exponential
profiles.\cite{Ball1967,Clarke1973,LouisClarke1986} These results have
provided important insight into how near-shore geometry controls
edge wave propagation. Exact solvability is exceptional, however, and
nonplanar or realistic bathymetries generally require numerical
treatment.\cite{HolmanBowen1979,OltmanShayHowd1993,SheremetGuza1999}

Power-law bathymetries, $h(x)\propto x^\alpha$, are of particular
interest because they provide a simple continuous
family connecting concave, plane, and convex beach profiles. Although
edge waves have been investigated numerically over several complex and
empirically specified
bathymetries,\cite{HolmanBowen1979,KirbyDalrympleLiu1981} and
one-dimensional long-wave solutions have been obtained for power-law
depth variations,\cite{BayindirFarazande2021} a systematic study of
how the edge wave spectrum and modal structure vary with the exponent
$\alpha$ appears to be lacking. In particular, to the best of our
knowledge, the exponent-dependent large-wavenumber scaling and the
associated singular-shoreline phase correction derived below have not
been reported previously.

Two features make the underlying eigenvalue problem particularly
delicate. First, the shoreline is a singular endpoint because the water
depth vanishes there. Second, a trapped mode must satisfy two
qualitatively different conditions: regularity at the shoreline and
exponential decay offshore. Direct boundary value calculations may
therefore become sensitive to the treatment of the shoreline, the
offshore truncation, or the simultaneous propagation of growing and
decaying solution components. Additional difficulties arise for
higher-order modes because their eigenfunctions contain nodes, and for
bathymetries with rapid or complicated variations in slope and
curvature. A formulation that treats the singular endpoint analytically
and converts the remaining problem into a local initial value evolution
is therefore especially attractive.

Here we develop an invariant imbedding formulation
\cite{BellmanWing1975} for edge waves over general one-dimensional
bathymetries. A logarithmic-derivative transformation converts the
second-order shallow water equation into a first-order Riccati equation.
The regular shoreline asymptotics provide the initial condition
analytically, while matching to the exponentially decaying solution on
a uniform offshore shelf yields a scalar eigenvalue condition. The
singular shoreline therefore need not be included as a numerical grid
point, and no artificial offshore boundary is required. The Riccati
formulation is particularly convenient for the nodeless fundamental
mode. For higher-order modes, where the logarithmic derivative develops
poles at the nodes of the eigenfunction, we use an equivalent
first-order linear system that remains regular as the surface elevation
passes through zero.

An important advantage of the invariant imbedding approach is its
flexibility as a local evolution formulation. Essentially arbitrary
one-dimensional bathymetries can be treated without changing the basic
structure of the method. Smooth profiles are integrated directly, and
piecewise smooth or discontinuous profiles are handled equally
naturally: a finite jump in the depth simply produces a corresponding
jump in the coefficients of the evolution equations, while the
propagated variables $\xi$ and $q=gh\xi'$ remain continuous. Thus no
layerwise approximation or separate interface matrix is required.
Unlike finite-difference formulations, the method also avoids a global
spatial discretization and matrix eigenvalue problem, while continuously
varying bathymetries need not be approximated by a sequence of discrete
layers as in conventional transfer matrix approaches.

The local evolution structure also makes the formulation particularly
well suited to more complicated extensions. Random bathymetric
fluctuations can be introduced directly into the evolution equations
and treated using standard stochastic techniques, providing a natural
route to systematic studies of disorder-induced attenuation and
localization. Cross-shore-dependent alongshore currents can likewise
be incorporated through the local intrinsic frequency
$\omega-k_yU(x)$ and the associated shear terms. The formulation
therefore provides not only a convenient method for the present
deterministic eigenvalue problem, but also a natural framework for
continuous, discontinuous, random, and flow-modified bathymetries.

We first validate the method against exact or analytical results for a
plane beach and for concave and convex exponential profiles. These
comparisons also show how terminating a beach profile with a
constant-depth shelf modifies weakly confined modes close to the
offshore cutoff. We then investigate systematically the family of
power-law beaches spanning concave, plane, and convex geometries. A
self-similar rescaling shows that their large-wavenumber spectra have
the asymptotic form
\[
    \Omega_n\sim\eta_n K^{2-\alpha},
\]
where $\eta_n$ is the $n$th eigenvalue of the corresponding limiting
scaled problem. A Wentzel--Kramers--Brillouin (WKB) analysis adapted to
the singular shoreline then provides an analytical approximation to
$\eta_n$. The resulting quantization condition contains an
exponent-dependent endpoint phase correction rather than the constant
Maslov shift of the conventional Bohr--Sommerfeld
rule.\cite{BenderOrszag1999} The WKB estimates agree closely with the
numerically obtained large-$K$ limits, with the agreement improving
rapidly with mode number.

The corresponding eigenfunctions provide a complementary spatial
description of the bathymetric dependence. Their characteristic
offshore extent scales as $K^{-1}$ in the large-$K$ regime, while the
prefactor depends strongly on the bathymetric exponent: concave
power-law beaches support broader modal structures, whereas convex
profiles produce stronger shoreline confinement. Finally, we apply the
method to an S-shaped hyperbolic-tangent bathymetry. This example is
locally linear at the shoreline but changes curvature farther offshore
and therefore illustrates the crossover between local shoreline
control at large $K$ and sensitivity to the global bathymetric profile
at smaller $K$.

The remainder of the paper is organized as follows.
Section~\ref{sec:model} presents the shallow-water model, the
shoreline regularity analysis, and the invariant imbedding formulation.
Section~\ref{sec:benchmarks} validates the method using classical
bathymetries. Section~\ref{sec:power_law} examines the spectra,
large-$K$ scaling, singular-endpoint WKB approximation, and
eigenfunctions of power-law beaches. Section~\ref{sec:tanh} considers
the S-shaped hyperbolic-tangent profile. The principal results and
possible extensions are summarized in Sec.~\ref{sec:conclusion}, and
the singular-endpoint WKB quantization condition is derived in
Appendix~\ref{app:wkb}.

\begin{figure}
  \centering
\includegraphics[width=8.6cm]{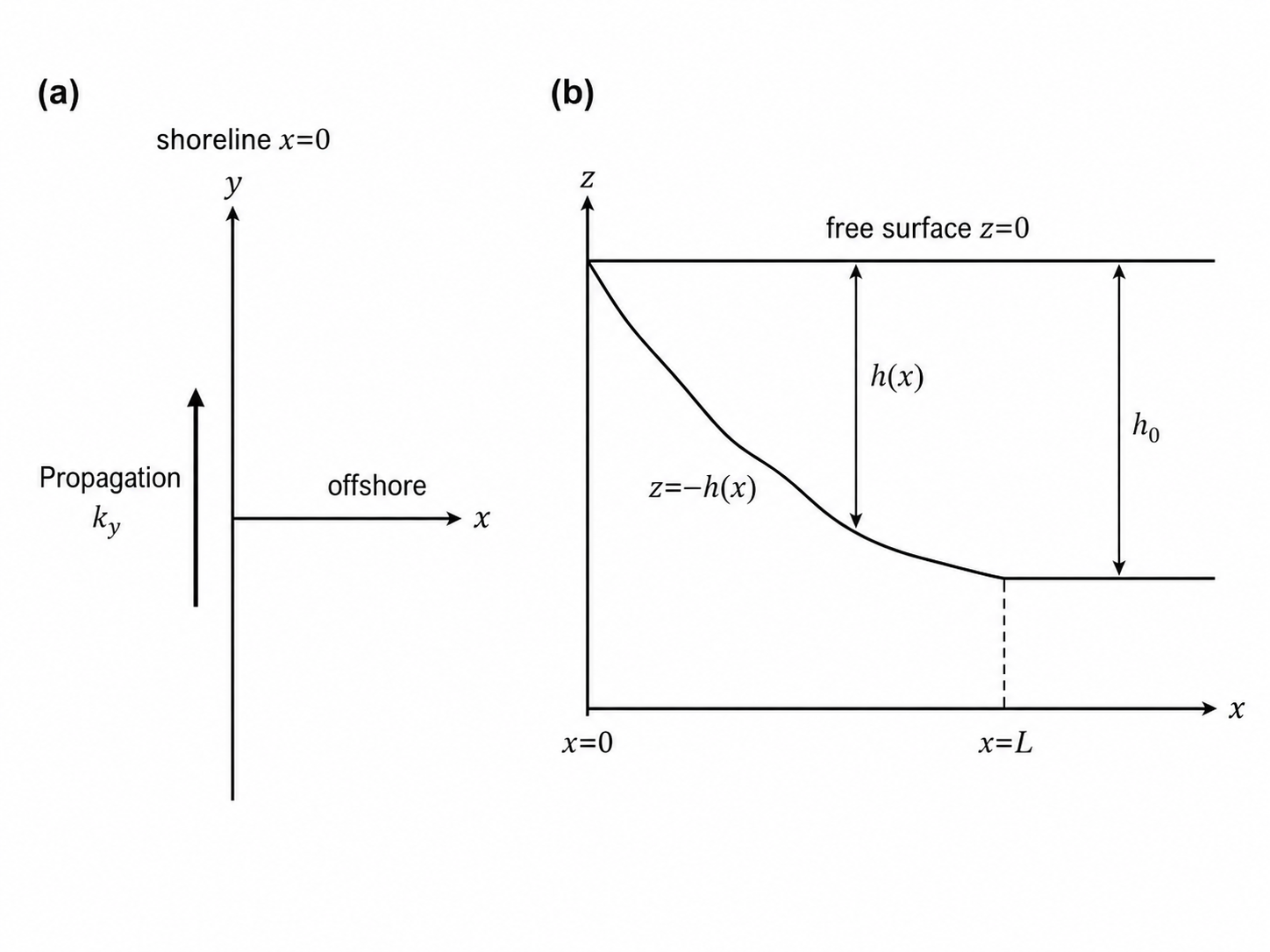}
 \caption{Geometry of the edge wave problem. (a) Plan view showing
propagation along the straight shoreline with alongshore wavenumber
$k_y$. (b) Cross-shore section showing the bathymetry $h(x)$ and the
uniform offshore shelf of depth $h_0$ for $x>L$.}
\label{fig0}
\end{figure}

\begin{figure}
  \centering
  \includegraphics[width=8cm]{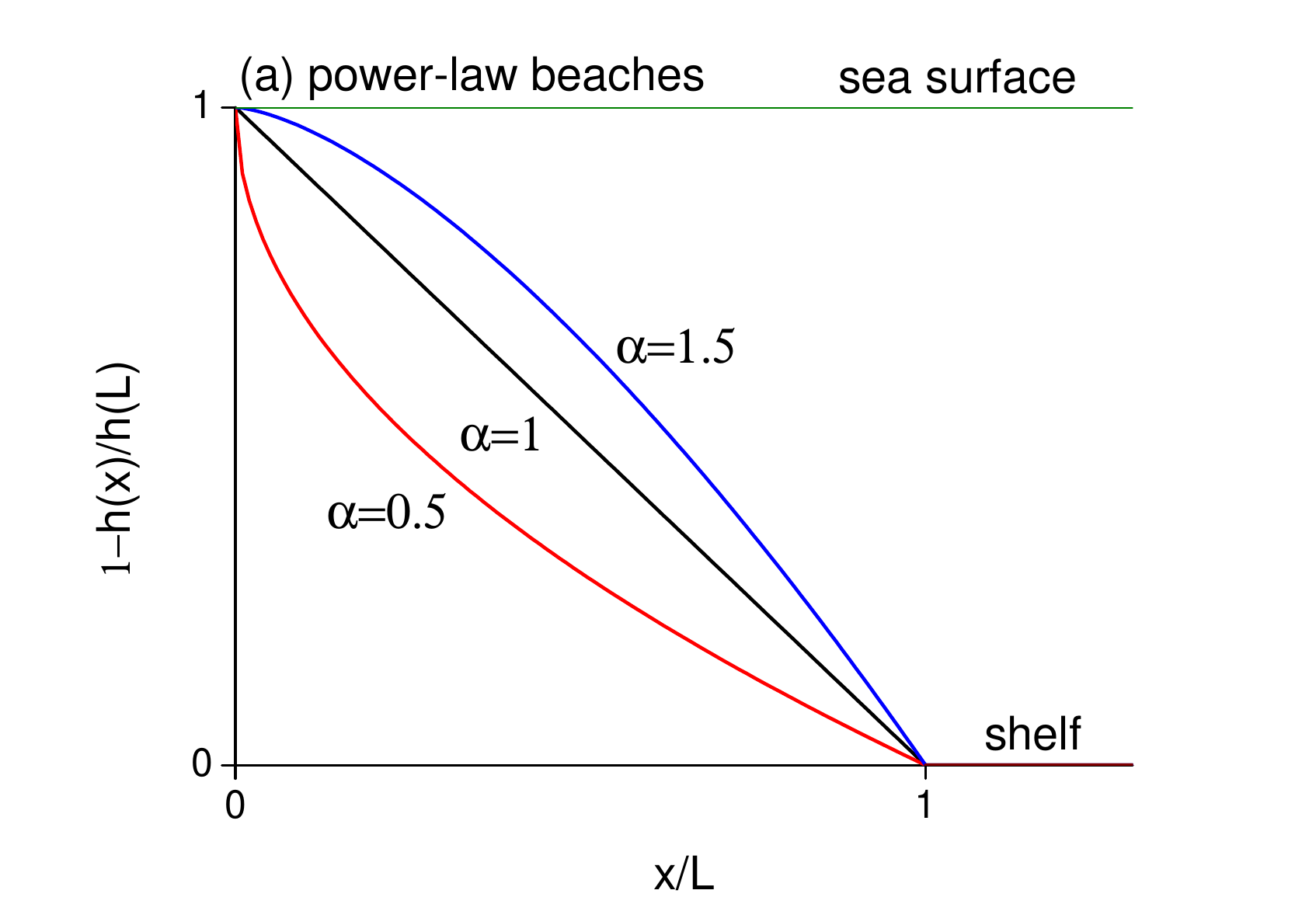}
  \includegraphics[width=8cm]{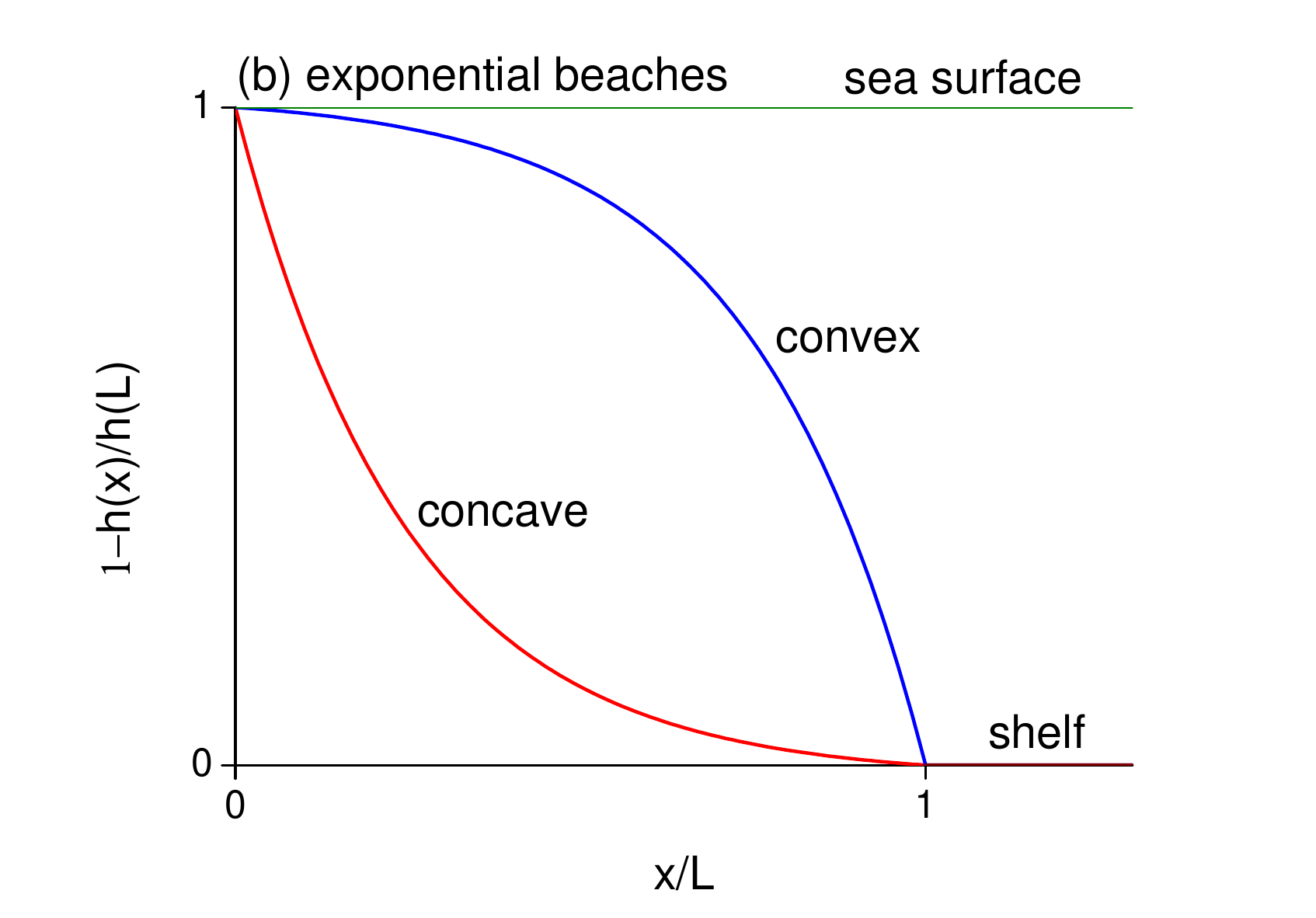}
  \includegraphics[width=8cm]{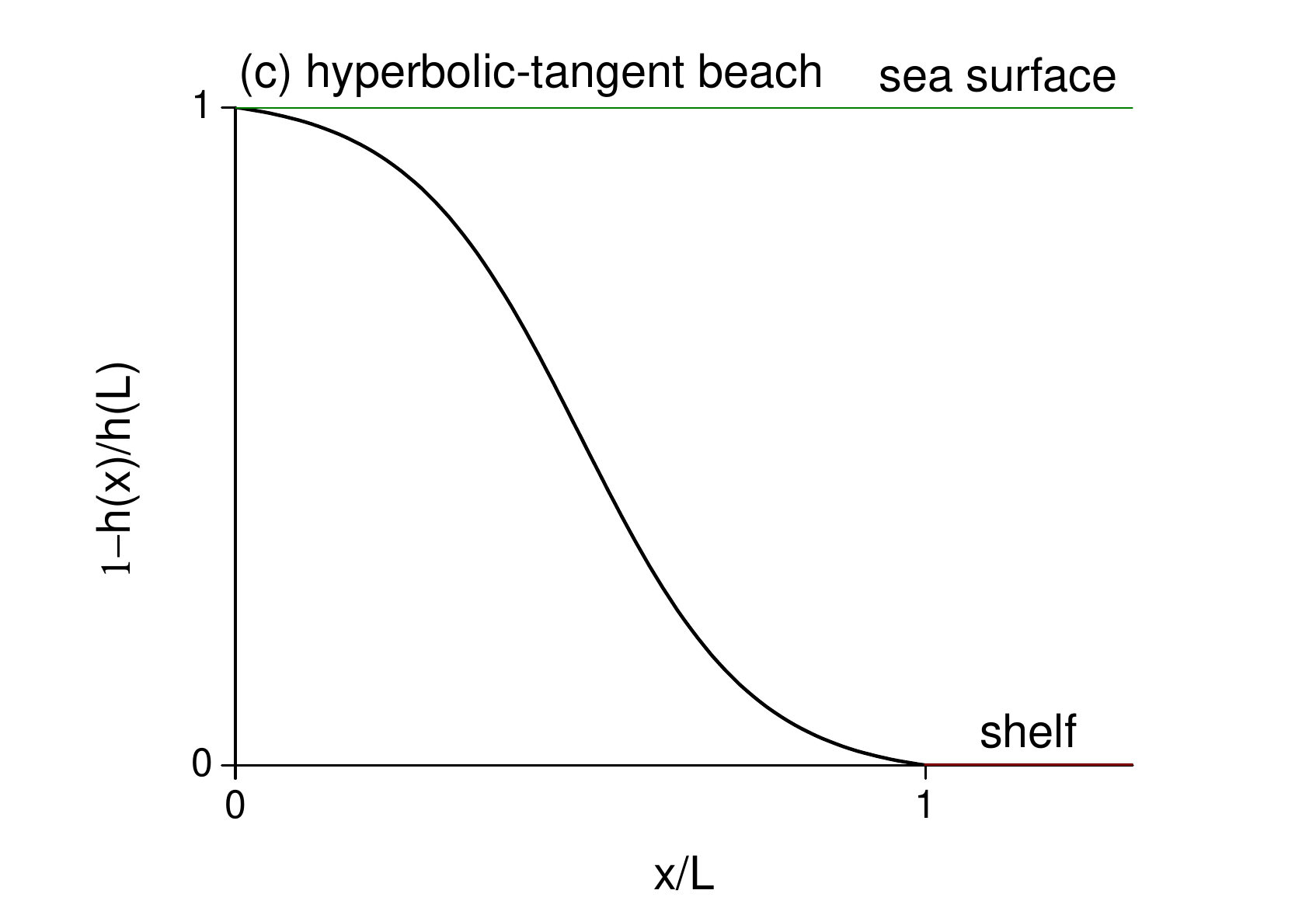}
 \caption{Representative normalized bathymetric profiles considered in this work,
plotted as $1-h(x)/h(L)$ versus $x/L$. Each beach profile for
$0\leq x\leq L$ is joined to a uniform shelf of depth $h(L)$ for
$x>L$. (a) Power-law beaches,
$h(x)/h(L)=(x/L)^\alpha$, for $\alpha=0.5$, $1$, and $1.5$.
(b) Concave and convex exponential profiles with $b=4$.
(c) S-shaped hyperbolic-tangent profile with $b=4$.
The horizontal green line denotes the undisturbed free surface.
}
\label{fig1}
\end{figure}

\section{Model, invariant imbedding, and numerical formulation}
\label{sec:model}

We consider linear shallow water waves propagating along a straight
shoreline over a one-dimensional bathymetry $h(x)$ that varies only in
the cross-shore direction $x$, as illustrated schematically in
Fig.~\ref{fig0}. The shoreline is located at $x=0$, the
positive $x$ direction points offshore, and the $y$ direction is parallel
to the shoreline. Assuming a harmonic dependence
$\exp(ik_y y-i\omega t)$, the linearized shallow water equations reduce
to
\begin{equation}
\frac{d}{dx}
\left[
g h(x)\frac{d\xi}{dx}
\right]
+
\left[
\omega^2-g h(x)k_y^2
\right]\xi
=0,
\label{eq:wave_equation}
\end{equation}
where $\xi(x)$ is the free-surface displacement, $k_y$ is the
alongshore wavenumber, $\omega$ is the angular frequency, and $g$ is
the gravitational acceleration. A trapped edge wave mode is required
to have a finite, nonzero free-surface displacement at the shoreline,
to satisfy the regular zero-flux condition
\begin{equation}
\lim_{x\to 0}g h(x)\xi'(x)=0,
\label{eq:shoreline_zero_flux}
\end{equation}
and to decay offshore. Here the prime denotes differentiation with respect to $x$. Since $h\xi'$ is proportional to the
depth-integrated cross-shore discharge,
Eq.~\eqref{eq:shoreline_zero_flux} expresses the vanishing of the
cross-shore flux as the water depth tends to zero.

We introduce the logarithmic-derivative, or Riccati, variable
\begin{equation}
Y(x)
=
g h(x)\frac{\xi'(x)}{\xi(x)}.
\label{eq:Y_definition}
\end{equation}
Substitution into Eq.~\eqref{eq:wave_equation} gives
\begin{equation}
Y'
=
-\omega^2
+
g h(x)k_y^2
-
\frac{Y^2}{g h(x)}.
\label{eq:imbed}
\end{equation}
The original second-order boundary value problem is thereby converted
into a first-order nonlinear initial value problem supplemented by an
offshore matching condition. The remaining issue is to determine the
appropriate initial condition at the singular shoreline.

Near the shoreline, we assume that the depth behaves as
\begin{equation}
h(x)\sim\mu x^\alpha,
\qquad
\mu>0,
\qquad
x\to0.
\label{eq:shore_asymptotic}
\end{equation}
For the regular branch considered here,
$\xi(x)\to\xi(0)$ with $0<|\xi(0)|<\infty$. To determine its leading
behavior explicitly, we integrate Eq.~\eqref{eq:wave_equation} from
the shoreline to a small distance $x$:
\[
g h(x)\xi'(x)
-
\lim_{s\to0}g h(s)\xi'(s)
=
-\int_0^x
\left[
\omega^2-g h(s)k_y^2
\right]\xi(s)\,ds .
\]
Using the zero-flux condition
Eq.~\eqref{eq:shoreline_zero_flux}, together with
$h(s)\sim\mu s^\alpha$ and $\xi(s)\to\xi(0)$, the term involving
$g h(s)k_y^2\xi(s)$ contributes only at
$O(x^{\alpha+1})$ and is therefore of higher order than the
$O(x)$ contribution from the frequency term. The leading behavior is
thus
\begin{equation}
g h(x)\xi'(x)
\sim
-\omega^2\xi(0)x,
\qquad
x\to0.
\label{eq:shoreline_flux}
\end{equation}
Substituting Eq.~\eqref{eq:shore_asymptotic} into
Eq.~\eqref{eq:shoreline_flux} gives
\[
\xi'(x)
\sim
-\frac{\omega^2\xi(0)}{g\mu}x^{1-\alpha}.
\]
Integrating this relation from $0$ to $x$, we obtain
\begin{equation}
\xi(x)
=
\xi(0)
\left[
1-
\frac{\omega^2}{g\mu(2-\alpha)}
x^{2-\alpha}
+
o\!\left(x^{2-\alpha}\right)
\right],
~~~
0<\alpha<2.
\label{eq:shoreline_xi_asymptotic}
\end{equation}
Thus, the regular solution approaches a finite, nonzero shoreline value
for $0<\alpha<2$. At the marginal value $\alpha=2$, the leading
correction becomes logarithmic, whereas for $\alpha>2$ it becomes
singular as $x\to0$. The class of regular shoreline modes considered
in this work is therefore restricted to $0<\alpha<2$.

Equations~\eqref{eq:shoreline_flux} and
\eqref{eq:shoreline_xi_asymptotic} imply the universal near-shore
behavior
\begin{equation}
Y(x)\sim-\omega^2x,
\qquad
x\to0,
\label{eq:Y_shore}
\end{equation}
independently of $\alpha$ within this range. Rather than integrating
from the singular endpoint itself, we start at a sufficiently small
$x_0>0$ and impose the asymptotic initial condition
\begin{equation}
Y(x_0)=-\omega^2x_0.
\label{eq:Y_initial}
\end{equation}

We assume that the depth becomes uniform beyond $x=L$,
\begin{equation}
h(x)=h_0,
\qquad
x\geq L,
\label{eq:shelf_depth}
\end{equation}
where $h_0=h(L)$ is the offshore shelf depth. In the uniform shelf,
Eq.~\eqref{eq:wave_equation} reduces to
\[
\frac{d^2\xi}{dx^2}
-
\left(
k_y^2-\frac{\omega^2}{g h_0}
\right)\xi
=0.
\]
Defining
\[
\kappa_0^2
=
k_y^2-\frac{\omega^2}{g h_0},
\]
the general shelf solution is a linear combination of
$\exp[\pm\kappa_0(x-L)]$. For a trapped mode, $\kappa_0$ is real and
positive, and requiring decay as $x\to\infty$ selects
\begin{equation}
\xi(x)
\propto
\exp[-\kappa_0(x-L)],
\qquad
\kappa_0
=
\sqrt{
k_y^2-\frac{\omega^2}{g h_0}
}.
\label{eq:shelf_solution}
\end{equation}
The corresponding value of the Riccati variable at the shelf junction
is
\begin{equation}
Y_0(\omega,k_y)
=
-g h_0
\sqrt{
k_y^2-\frac{\omega^2}{g h_0}
}.
\label{eq:Y_shelf}
\end{equation}
Exponential localization requires
\begin{equation}
k_y^2>\frac{\omega^2}{g h_0},
\label{eq:localization_condition}
\end{equation}
with equality defining the shelf cutoff, at which
$\kappa_0\to0$ and the offshore decay length $\kappa_0^{-1}$ diverges.

Let $Y(x;\omega,k_y)$ denote the solution of
Eq.~\eqref{eq:imbed} initialized by Eq.~\eqref{eq:Y_initial}. Matching
it at $x=L$ to the exponentially decaying shelf solution gives the
scalar eigenvalue condition
\begin{equation}
F(\omega,k_y)
\equiv
Y(L;\omega,k_y)-Y_0(\omega,k_y)
=0.
\label{eq:eigenvalue_condition_Y}
\end{equation}
The edge wave spectrum is therefore obtained from an initial value
integration followed by a scalar root search. This Riccati formulation
is particularly convenient for the nodeless fundamental mode.

For higher-order modes, however, $Y(x)$ develops poles whenever
$\xi(x)$ passes through zero. To avoid these coordinate singularities,
we introduce the depth-weighted derivative
\begin{equation}
q(x)=g h(x)\xi'(x)
\label{eq:q_definition}
\end{equation}
and solve the equivalent first-order linear system
\begin{align}
\xi'(x)
&=
\frac{q(x)}{g h(x)},
\nonumber\\
q'(x)
&=
\left[
g h(x)k_y^2-\omega^2
\right]\xi(x).
\label{eq:eve1}
\end{align}
Because the system is linear, its overall normalization is arbitrary.
Using the regular shoreline asymptotics, we choose
\begin{align}
\xi(x_0)&=1,
\nonumber\\
q(x_0)
&=
\xi(x_0)Y(x_0)
\simeq
-\omega^2x_0.
\label{eq:eve2}
\end{align}
Matching to the exponentially decaying shelf solution then gives
\begin{equation}
q(L)
+
g h_0
\sqrt{
k_y^2-\frac{\omega^2}{g h_0}
}
\,\xi(L)
=0.
\label{eq:eigenvalue_condition_linear}
\end{equation}
Unlike the Riccati equation, the linear system
\eqref{eq:eve1} remains regular as $\xi(x)$ passes through zero and
can therefore be used to determine both the fundamental and
higher-order modes.

For numerical calculations, we introduce the dimensionless variables
\begin{align}
&\Omega
=
\frac{\omega^2L^2}{g h_0},
\qquad
K
=
k_yL,
\qquad
\widetilde{x}
=
\frac{x}{L},
\nonumber\\
&H(\widetilde{x})
=
\frac{h(x)}{h_0},
\qquad
Q(\widetilde{x})
=
\frac{L}{g h_0}q(x).
\label{eq:dimensionless_variables}
\end{align}
Equation~\eqref{eq:eve1} then becomes
\begin{align}
\frac{d\xi}{d\widetilde{x}}
&=
\frac{Q}{H},
\nonumber\\
\frac{dQ}{d\widetilde{x}}
&=
\left(
K^2H-\Omega
\right)\xi.
\label{eq:dimensionless_system}
\end{align}
The dimensionless shoreline initial conditions are
\begin{align}
\xi(\widetilde{x}_0)&=1,
\nonumber\\
Q(\widetilde{x}_0)&=-\Omega\widetilde{x}_0,
\label{eq:dimensionless_initial}
\end{align}
and the shelf-matching condition becomes
\begin{equation}
Q(1)+\sqrt{K^2-\Omega}\,\xi(1)=0.
\label{eq:dimensionless_matching}
\end{equation}
Exponentially trapped modes satisfy
\begin{equation}
\Omega<K^2,
\label{eq:cutoff}
\end{equation}
with $\Omega=K^2$ defining the shelf cutoff.

The shallow water formulation additionally requires the relevant
horizontal length scales to remain large compared with the local water
depth. In the uniform offshore shelf, the decay constant $\kappa_0$
defined in Eq.~\eqref{eq:shelf_solution} satisfies
$0<\kappa_0<k_y$ for a trapped mode. A convenient sufficient condition
for both the alongshore variation and the offshore decay to remain
within the shallow water regime is therefore
\begin{equation}
k_yh_0
=
K\frac{h_0}{L}
\ll1.
\label{eq:shallow_condition}
\end{equation}
Consequently, the formal large-$K$ limit considered below should be
understood physically as the intermediate asymptotic regime
\begin{equation}
1\ll K\ll\frac{L}{h_0},
\label{eq:intermediate_regime}
\end{equation}
which can be well developed for a shallow beach with $h_0/L\ll1$.
For still larger $K$, finite-depth dispersion would eventually
invalidate the shallow water approximation.

For each prescribed value of $K$,
Eq.~\eqref{eq:dimensionless_system} was integrated using DIVPAG from
the IMSL Fortran Numerical Library, a double-precision adaptive
initial value ODE solver, with absolute and relative error tolerances
of $10^{-8}$ and $10^{-6}$, respectively. The corresponding eigenvalue
$\Omega$ was obtained by applying the IMSL routine DZBREN, a bracketed
Brent-type root-finding algorithm, to
Eq.~\eqref{eq:dimensionless_matching}. The root-finding tolerance was
chosen between $10^{-6}$ and $10^{-8}$, depending on the required
numerical accuracy.

Once an eigenvalue had converged,
Eq.~\eqref{eq:dimensionless_system} was integrated again at the
corresponding pair $(K,\Omega)$ to reconstruct the eigenfunction
$\xi(\widetilde{x})$. The modal index $n$ was assigned from the number
of zero crossings of the reconstructed eigenfunction, and each modal
branch was then tracked continuously as $K$ was varied. The linear
system is numerically convenient for this purpose because it remains
regular at every node; moreover, its homogeneous character makes the
overall normalization of the eigenfunction immaterial to the
eigenvalue condition.

In all calculations reported below, we used
$\widetilde{x}_0=10^{-8}$. Convergence with respect to the shoreline
starting point was verified for $\alpha=1.8$, the exponent considered
closest to the marginal value $\alpha=2$. Reducing
$\widetilde{x}_0$ from $10^{-8}$ to $10^{-10}$ produced no discernible
change in the scaled eigenvalue $\Omega/K^{2-\alpha}$ over the common
range of $K$. Representative calculations for the power-law and
hyperbolic-tangent bathymetries were also repeated with tighter
integration and root-finding tolerances; the resulting relative changes
in the eigenvalues were below
$10^{-3}$.

The representative bathymetries examined in this work are shown in
Fig.~\ref{fig1}. They comprise plane and power-law beaches, concave and
convex exponential profiles, and an S-shaped hyperbolic-tangent profile,
each joined continuously at $\widetilde{x}=1$ to a uniform offshore
shelf.

\begin{figure}
  \centering
  \includegraphics[width=8.6cm]{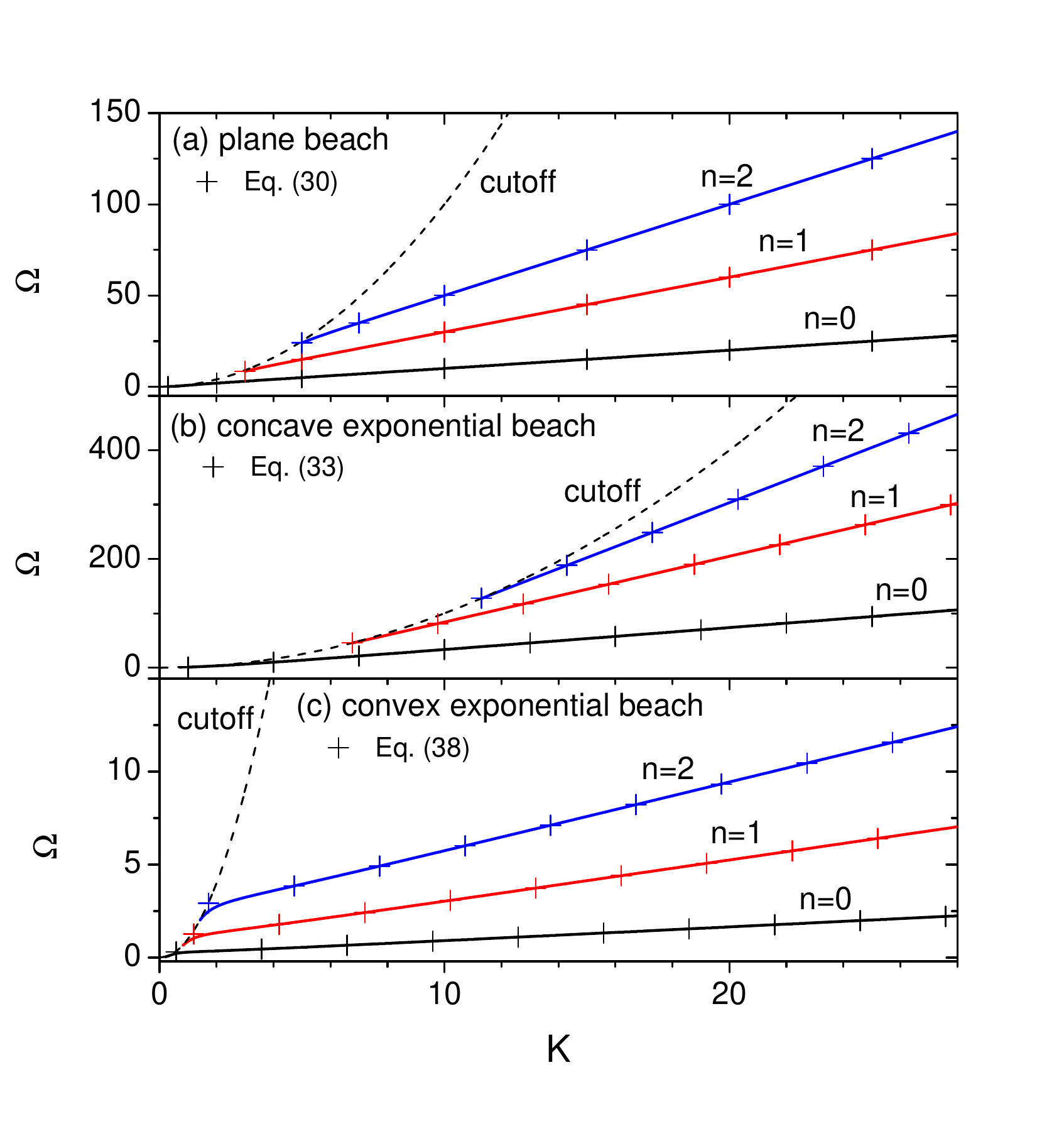}
\caption{Dispersion relations for the first three edge-wave modes on
(a) a plane beach, (b) a concave exponential beach, and
(c) a convex exponential beach, each joined to a uniform offshore shelf.
Solid curves show the present numerical results. Crosses denote the exact
finite-shelf solutions in (a) and the analytical infinite-profile results
of Eqs.~\eqref{eq:ball} and \eqref{eq:clarke} in (b) and (c),
respectively. The branches correspond to $n=0,1,2$, and dashed curves
show the cutoff $\Omega=K^2$. The vertical scale differs among panels.}
\label{fig2}
\end{figure}

\section{Benchmark tests for classical bathymetric profiles}
\label{sec:benchmarks}

We first validate the formulation against three classical bathymetric
profiles for which exact or analytical reference results are available.
The plane-beach problem terminated by a uniform shelf provides an exact
benchmark for the same finite-shelf geometry used in the numerical
calculation. The exponential profiles provide analytical reference
solutions for beaches extending indefinitely offshore and therefore
also allow us to examine the effect of replacing their offshore
continuations by a constant-depth shelf.

\subsection{Plane beach}

For a plane beach extending indefinitely offshore, the classical
shallow water dispersion relation is
\begin{equation}
\omega^2
=
g k_y(2n+1)\tan\beta,
\qquad
n=0,1,2,\cdots,
\label{eq:plane_beach}
\end{equation}
where $\beta$ is the beach angle.\cite{Eckart1951,Johnson2007} Since
$h(L)=L\tan\beta=h_0$, Eq.~\eqref{eq:plane_beach} takes the
dimensionless form
\begin{equation}
\Omega=(2n+1)K.
\label{eq:pbdr1}
\end{equation}

In the present geometry, however, the plane beach is terminated at
$x=L$ and joined to a uniform offshore shelf. The corresponding
shallow water edge wave problem was analyzed by Sch\"affer and
Jonsson.\cite{SchafferJonsson1992} An exact dispersion relation for
this finite-shelf configuration can be obtained by matching the
shoreline-regular solution over the sloping region to the exponentially
decaying shelf solution. Introducing
$\chi=2K\widetilde{x}$, the shoreline-regular solution over the
sloping region can be written as
\cite{Eckart1951,SchafferJonsson1992}
\begin{equation}
\xi(\chi)
=
e^{-\chi/2}M(\widetilde{a},1,\chi),
\qquad
\widetilde{a}
=
\frac{1}{2}
\left(
1-\frac{\Omega}{K}
\right),
\label{eq:plane_beach_solution}
\end{equation}
where $M$ denotes the confluent hypergeometric function of the first
kind. Defining the dimensionless shelf decay parameter by
\begin{equation}
\lambda
=
1-\frac{\Omega}{K^2}
>0,
\label{eq:plane_lambda}
\end{equation}
continuity of $\xi$ and of the flux $gh\xi'$ at the junction, which
here is equivalent to continuity of the logarithmic derivative, gives
\begin{equation}
\left.
\frac{d}{d\chi}
\ln
\left[
e^{-\chi/2}M(\widetilde{a},1,\chi)
\right]
\right|_{\chi=2K}
=
-\frac{\sqrt{\lambda}}{2}.
\label{eq:pbdr2}
\end{equation}
For a plane beach extending indefinitely offshore, decay at infinity
requires $\widetilde{a}=-n$, and Eq.~\eqref{eq:pbdr1} is recovered.

Figure~\ref{fig2}(a) compares the numerical eigenvalues obtained from
the present formulation with the roots of the exact finite-shelf
condition, Eq.~\eqref{eq:pbdr2}, for $n=0,1,$ and $2$. The two sets of
results are indistinguishable on the scale of the figure. Because this
comparison uses exactly the same bathymetric geometry and offshore
boundary condition, it provides a direct test of the numerical
integration, mode identification, and eigenvalue search.

\subsection{Concave exponential beach}

We next consider the concave exponential profile introduced by
Ball,\cite{Ball1967}
\begin{equation}
h(x)=h_1\left(1-e^{-ax}\right),
\qquad
a>0,
\end{equation}
which approaches the constant depth $h_1$ as $x\to\infty$. In the
present finite-shelf geometry, the normalized profile is
\begin{equation}
H(\widetilde{x})
=
\frac{1-e^{-b\widetilde{x}}}{1-e^{-b}},
\qquad
b=aL,
\qquad
0\leq\widetilde{x}\leq1,
\label{eq:concave_H}
\end{equation}
with $H=1$ for $\widetilde{x}\geq1$.

In the present normalization, Ball's analytical dispersion relation
for the profile extending indefinitely offshore is
\cite{Ball1967}
\begin{equation}
\Omega
=
\frac{b^2}{2(1-e^{-b})}
\left[
(2n+1)
\sqrt{1+\frac{4K^2}{b^2}}
-
(2n^2+2n+1)
\right],
\label{eq:ball}
\end{equation}
subject to the existence condition
\begin{equation}
\Omega
\geq
\frac{n(n+1)b^2}{1-e^{-b}}.
\label{eq:ball_existence}
\end{equation}

Figure~\ref{fig2}(b) compares Eq.~\eqref{eq:ball} with the numerical
results for $n=0,1,$ and $2$, taking $b=4$. Excellent agreement is
obtained over the range shown. The two problems are not mathematically
identical: Ball's profile approaches its limiting offshore depth only
asymptotically, whereas the numerical profile is replaced by a uniform
shelf at $\widetilde{x}=1$. The close agreement therefore shows that
this change in offshore continuation has little effect in the present
case.

This can be understood from the small bed gradient at the junction:
\begin{equation}
\left.
\frac{d}{d\widetilde{x}}
\left[
1-H(\widetilde{x})
\right]
\right|_{\widetilde{x}=1}
=
-\frac{be^{-b}}{1-e^{-b}}
\approx
-0.075,
\qquad
b=4.
\label{eq:concave_end_slope}
\end{equation}
The profile is already nearly horizontal at $\widetilde{x}=1$, so
replacing its weakly varying offshore tail by a uniform shelf produces
only a small perturbation to the trapped modes.

\subsection{Convex exponential beach}

For the convex exponential profile
\begin{equation}
h(x)=h_1\left(e^{ax}-1\right),
\qquad
a>0,
\end{equation}
the normalized finite-shelf bathymetry is
\begin{equation}
H(\widetilde{x})
=
\frac{e^{b\widetilde{x}}-1}{e^b-1},
\qquad
0\leq\widetilde{x}\leq1,
\label{eq:convex_H}
\end{equation}
with $H=1$ for $\widetilde{x}\geq1$. The analytical dispersion
relation obtained by Clarke for the profile extending indefinitely
offshore\cite{Clarke1973} takes the form
\begin{equation}
\Omega
=
\frac{b^2}{2(e^b-1)}
\left[
(2n+1)
\sqrt{1+\frac{4K^2}{b^2}}
+
2n^2+2n+1
\right].
\label{eq:clarke}
\end{equation}

Figure~\ref{fig2}(c) compares Eq.~\eqref{eq:clarke} with the present
numerical results for $n=0,1,$ and $2$, again taking $b=4$. The
agreement is excellent except near the shelf cutoff at small $K$.
This difference should not be interpreted as a loss of numerical
accuracy, because Eq.~\eqref{eq:clarke} and the numerical calculation
have different offshore continuations. Close to cutoff, the modes are
only weakly confined, extend farther offshore, and therefore become
particularly sensitive to this difference.

The effect is considerably stronger than for the concave profile
because the bed gradient at the junction is much larger:
\begin{equation}
\left.
\frac{d}{d\widetilde{x}}
\left[
1-H(\widetilde{x})
\right]
\right|_{\widetilde{x}=1}
=
-\frac{be^b}{e^b-1}
\approx
-4.075,
\qquad
b=4.
\label{eq:convex_end_slope}
\end{equation}
Thus, replacing the exponentially increasing continuation by a uniform
shelf produces a pronounced change in the bathymetry at
$\widetilde{x}=1$, which is sensed most strongly by modes close to
cutoff.

Taken together, these comparisons validate the formulation for both
the fundamental and higher-order modes. In particular, the agreement
for the $n=1$ and $n=2$ branches confirms that the first-order linear
system remains numerically regular as $\xi$ passes through its nodes:
no switching of variables or special treatment of the zero crossings
is required. All benchmark calculations were performed using the same
initialization, integration tolerances, and bracketed root-finding
procedure described in Sec.~\ref{sec:model}, without profile-specific
adjustment. The plane-beach comparison provides an exact test of the
complete finite-shelf calculation, while the exponential examples
separate genuine effects of the offshore bathymetry from numerical
error.

\begin{figure}
  \centering
  \includegraphics[width=8.65cm]{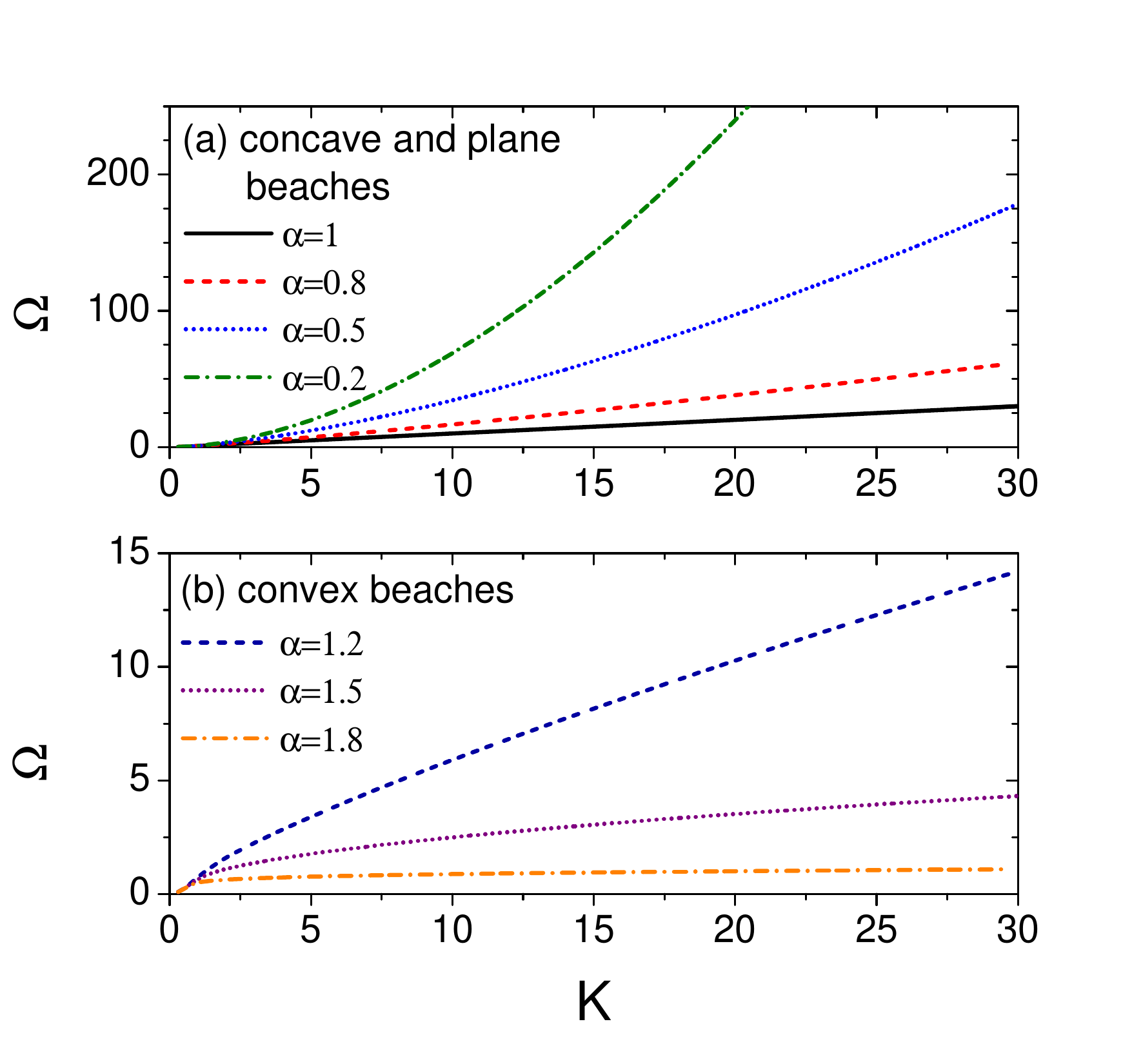}
 \caption{
Fundamental-mode dispersion for power-law beaches
$h(x)\propto x^\alpha$: (a) concave profiles, $\alpha<1$, together
with the plane beach $\alpha=1$, and (b) convex profiles, $\alpha>1$.
The large-$K$ behavior follows the scaling
$\Omega\sim K^{2-\alpha}$, examined in Fig.~\ref{fig4}.
}
\label{fig3}
\end{figure}

\section{Edge wave modes on power-law beaches}
\label{sec:power_law}

\subsection{Fundamental-mode dispersion}

We now consider power-law beaches terminated by a uniform offshore
shelf:
\begin{equation}
H(\widetilde{x})
=
\widetilde{x}^{\alpha},
\qquad
0<\alpha<2,
\qquad
0\leq\widetilde{x}\leq1.
\label{eq:power_law_H}
\end{equation}
The case $\alpha=1$ corresponds to a plane beach, while
$\alpha<1$ and $\alpha>1$ describe concave and convex profiles,
respectively. The restriction $\alpha<2$ is associated with the
singular character of the shoreline. At $\alpha=2$, the near-shore
correction to a finite, nonzero surface displacement becomes
logarithmic, and the regular shoreline class considered in this work
ceases to apply.

Figure~\ref{fig3} shows the numerically calculated dispersion relation
of the fundamental mode for several values of $\alpha$. At fixed $K$,
the dimensionless eigenvalue $\Omega$ increases monotonically as
$\alpha$ decreases. Thus, concave beaches support higher
fundamental-mode frequencies than convex beaches at the same
alongshore wavenumber. More importantly, the curves exhibit different
large-$K$ growth laws. We next show that these arise from a
self-similar limiting eigenvalue problem intrinsic to the power-law
bathymetry.

\subsection{Large-\texorpdfstring{$K$}{K} scaling and
singular-endpoint WKB analysis}

To expose the large-$K$ structure, we introduce
\begin{equation}
\rho=K\widetilde{x},
\qquad
\eta=\frac{\Omega}{K^{2-\alpha}}.
\label{eq:scaled_variables}
\end{equation}
The dimensionless wave equation then becomes
\begin{equation}
\frac{d}{d\rho}
\left(
\rho^\alpha\frac{d\xi}{d\rho}
\right)
+
\left(
\eta-\rho^\alpha
\right)\xi
=0.
\label{eq:scaled}
\end{equation}
The shelf junction is at $\rho=K$ and therefore recedes to infinity
as $K\to\infty$. The limiting problem is consequently defined on the
half-line $0<\rho<\infty$, with the regular shoreline condition at
$\rho=0$ and exponential decay as $\rho\to\infty$.

We denote by
\begin{equation}
\eta_n=\eta_n(\alpha),
\qquad
n=0,1,2,\cdots,
\label{eq:eta_definition}
\end{equation}
the exact eigenvalues of this limiting scaled problem. Equivalently,
within the shallow water model,
\begin{equation}
\eta_n
=
\lim_{K\to\infty}
\frac{\Omega_n(K)}{K^{2-\alpha}},
\label{eq:eta_limit}
\end{equation}
provided the limit is taken within the range in which the
shallow water approximation remains applicable. Thus, $\eta_n$ is not
a WKB quantity; it is the asymptotic spectral coefficient defined by
the limiting eigenvalue problem. The WKB analysis below provides an
analytical approximation to this coefficient.

Here and below, $K\to\infty$ denotes the formal asymptotic limit of
the shallow water model. Physically, the corresponding large-$K$
regime is understood subject to
Eq.~\eqref{eq:intermediate_regime}.

Within the oscillatory region, the local WKB wavenumber is
\begin{equation}
k(\rho)
=
\left(
\frac{\eta-\rho^\alpha}{\rho^\alpha}
\right)^{1/2},
\qquad
0<\rho<\rho_t,
\label{eq:wkb_wavenumber_turning_point}
\end{equation}
where
\begin{equation}
\rho_t=\eta^{1/\alpha}
\label{eq:rho_t}
\end{equation}
is the outer turning point. The endpoint $\rho=0$ is singular because
the coefficient multiplying the highest derivative vanishes there.
Consequently, the conventional Bohr--Sommerfeld quantization rule
with a fixed endpoint phase cannot be used.

The origin of the modified endpoint phase can be seen by considering
the local shoreline problem. Near $\rho=0$, the regular solution of
Eq.~\eqref{eq:scaled} reduces to a Bessel-type solution whose phase at
large argument depends explicitly on the exponent $\alpha$. Matching
this shoreline-regular solution to the WKB form in their common
overlap region, and matching at the ordinary outer turning point,
gives
\begin{equation}
\int_0^{\rho_t}k(\rho)\,d\rho
=
\pi
\left[
n+\frac{1}{2(2-\alpha)}
\right],
\qquad
n=0,1,2,\cdots.
\label{eq:wkb_quantization}
\end{equation}
The term $1/[2(2-\alpha)]$ is therefore a
\emph{singular-shoreline phase correction}, determined by the local
power-law behavior of the depth rather than by an empirical fit. In
contrast to the fixed Maslov contribution associated with a regular
endpoint or turning point, it records the way in which the vanishing
depth modifies the near-shore phase of the wave. For $\alpha=1$ the
shoreline is locally a plane beach and the familiar $1/2$ correction
is recovered. A detailed derivation from the shoreline Bessel solution
is given in Appendix~\ref{app:wkb}.

Introducing $\rho=\rho_t s$, the phase integral becomes
\begin{align}
&\int_0^{\rho_t}k(\rho)\,d\rho
=
\eta^{1/\alpha}C_\alpha,
\nonumber\\
&C_\alpha
=
\int_0^1
\left(
s^{-\alpha}-1
\right)^{1/2}ds
=
\frac{1}{\alpha}
B\left(
\frac{1}{\alpha}-\frac{1}{2},
\frac{3}{2}
\right),
\label{eq:C_alpha}
\end{align}
where $B(p,q)$ is the Euler beta function. Since the integrand behaves
as $s^{-\alpha/2}$ near $s=0$, the integral converges if and only if
$0<\alpha<2$. The WKB approximation to the exact scaled eigenvalue
$\eta_n$ is therefore
\begin{equation}
\eta_n^{\mathrm{WKB}}
=
\left\{
\frac{
\pi\left[
n+\frac{1}{2(2-\alpha)}
\right]
}{
C_\alpha
}
\right\}^{\alpha}.
\label{eq:wkb}
\end{equation}

The asymptotic dispersion relation itself is
\begin{equation}
\Omega_n(K)
\sim
\eta_n K^{2-\alpha},
\qquad
K\to\infty,
\label{eq:wkb_dispersion}
\end{equation}
where $\eta_n$ is the exact eigenvalue of the limiting scaled problem,
whereas $\eta_n^{\mathrm{WKB}}$ in Eq.~\eqref{eq:wkb} is its WKB
approximation. This distinction will be maintained below when comparing
the asymptotic theory with the finite-$K$ numerical results.

For $\alpha=1$, $C_1=\pi/2$, and Eq.~\eqref{eq:wkb} gives
$\eta_n^{\mathrm{WKB}}=2n+1$. In this special case, the WKB
value coincides with the exact eigenvalue of the limiting scaled
problem. Hence, for the finite-shelf problem,
\[
    \Omega_n(K)\sim(2n+1)K,
    \qquad K\to\infty,
\]
recovering the exact classical dispersion relation of an indefinitely
extending plane beach.

As $\alpha\to2^{-}$, both $C_\alpha$ and the singular-shoreline phase
correction diverge, showing that the asymptotic construction becomes
nonuniform in this marginal limit. At $\alpha=2$, the WKB phase
accumulated near the shoreline diverges logarithmically, whereas for
$\alpha>2$ it diverges algebraically. This behavior is consistent with
the breakdown of the regular finite, nonzero shoreline class at
$\alpha=2$.

\begin{figure*}
  \centering
  \includegraphics[width=0.86\textwidth]{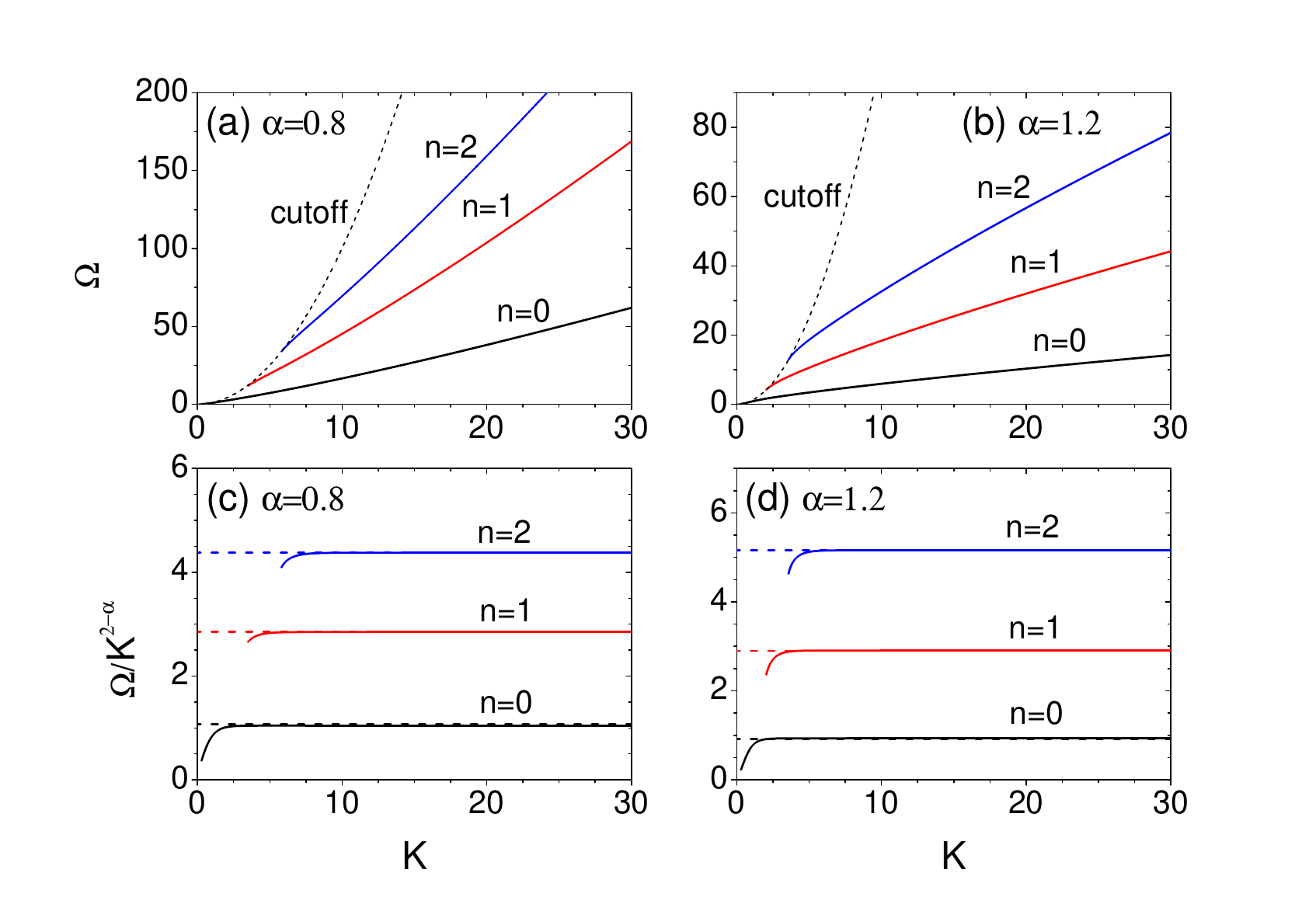}
  \caption{Dispersion relations and scaled eigenvalues for power-law beaches
$h(x)\propto x^\alpha$. Panels (a) and (b) show $\Omega_n(K)$ for
$n=0,1,2$ at $\alpha=0.8$ and $1.2$, with the dashed curves marking
the shelf cutoff $\Omega=K^2$. Panels (c) and (d) show
$\Omega_n/K^{2-\alpha}$; horizontal dashed lines denote the WKB
estimates $\eta_n^{\mathrm{WKB}}$. The numerical curves approach the
large-$K$ limits $\eta_n$ and agree closely with the WKB predictions.}
\label{fig4}
\end{figure*}

\subsection{Numerical verification of the asymptotic scaling and WKB
approximation}

Figures~\ref{fig4}(a) and \ref{fig4}(b) show the numerically calculated
dispersion branches for the first three modes for $\alpha=0.8$ and
$1.2$, respectively. These are finite-$K$ eigenvalues of the original
finite-shelf problem. The corresponding ratios
\[
\eta_n^{\mathrm{num}}(K)
\equiv
\frac{\Omega_n(K)}{K^{2-\alpha}}
\]
are shown in Figs.~\ref{fig4}(c) and \ref{fig4}(d). As $K$ increases,
$\eta_n^{\mathrm{num}}(K)$ approaches a plateau, providing a numerical
estimate of the exact limiting eigenvalue $\eta_n$ defined in
Eq.~\eqref{eq:eta_limit}. The horizontal reference lines show instead
the analytical WKB estimates $\eta_n^{\mathrm{WKB}}$ from
Eq.~\eqref{eq:wkb}. The figures therefore distinguish three separate
quantities: the finite-$K$ numerical eigenvalues, their asymptotic
large-$K$ limits $\eta_n$, and the WKB approximations
$\eta_n^{\mathrm{WKB}}$ to those limits.

Deviations from the limiting behavior are largest at small $K$,
particularly near the shelf cutoff $\Omega=K^2$. In this regime the
modes are weakly confined, the eigenfunctions extend farther offshore,
and the shelf junction remains dynamically important. As $K$
increases, the modes become increasingly localized near the shoreline,
the influence of the finite shelf recedes, and
$\eta_n^{\mathrm{num}}(K)$ approaches its limiting value.

Table~\ref{table1} compares the numerical large-$K$ estimates of
$\eta_n$ with the WKB values $\eta_n^{\mathrm{WKB}}$. For the
fundamental mode the relative discrepancy is only a few percent, while
the agreement improves rapidly with mode number and reaches the
$10^{-3}$ level for the higher branches considered. This trend is
consistent with the semiclassical character of the WKB approximation:
higher-order modes accumulate a larger phase between the singular
shoreline and the outer turning point and are therefore described more
accurately by the asymptotic quantization condition.

Except for the plane-beach case $\alpha=1$, for which the eigenvalues
are known exactly, the scaled eigenvalues for the power-law profiles
considered here are obtained numerically. Numerical convergence was
therefore checked independently by repeating representative
calculations with tighter integration and root-finding tolerances. In particular, for the relatively
singular case $\alpha=1.8$, reducing the initial integration point from
$\widetilde{x}_0=10^{-8}$ to $10^{-10}$ produced no discernible change
in $\Omega_n/K^{2-\alpha}$ on the scale reported. Representative
power-law calculations were also repeated with tighter ODE and
root-finding tolerances, giving relative changes in the computed
eigenvalues below
$10^{-3}$.
These tests, together with the exact and analytical benchmarks of
Sec.~\ref{sec:benchmarks}, provide independent checks on both the
shoreline initialization and the numerical integration.

\begin{table}[!t]
\centering
\caption{Comparison of the WKB estimates
\(\eta_n^{\mathrm{WKB}}\) with the numerical large-\(K\) estimates
\(\eta_n^{\mathrm{num}}\) of the scaled eigenvalues
\(\eta_n\). The relative error is defined as
\(\left|\eta_n^{\mathrm{WKB}}-\eta_n^{\mathrm{num}}\right|
 /\eta_n^{\mathrm{num}}\).}
\label{table1}
\begin{tabular}{c c c c c}
\hline
\(\alpha\) & \(n\) &
\(\eta_n^{\mathrm{WKB}}\) &
\(\eta_n^{\mathrm{num}}\) &
Relative error (\%) \\
\hline
0.8 & 0 & 1.073 & 1.045 & 2.7 \\
0.8 & 1 & 2.857 & 2.848 & 0.3 \\
0.8 & 2 & 4.380 & 4.375 & 0.1 \\
1.2 & 0 & 0.921 & 0.935 & 1.5 \\
1.2 & 1 & 2.898 & 2.907 & 0.3 \\
1.2 & 2 & 5.153 & 5.159 & 0.1 \\
\hline
\end{tabular}
\end{table}

\FloatBarrier

\begin{figure*}
  \centering
  \includegraphics[width=0.78\textwidth]{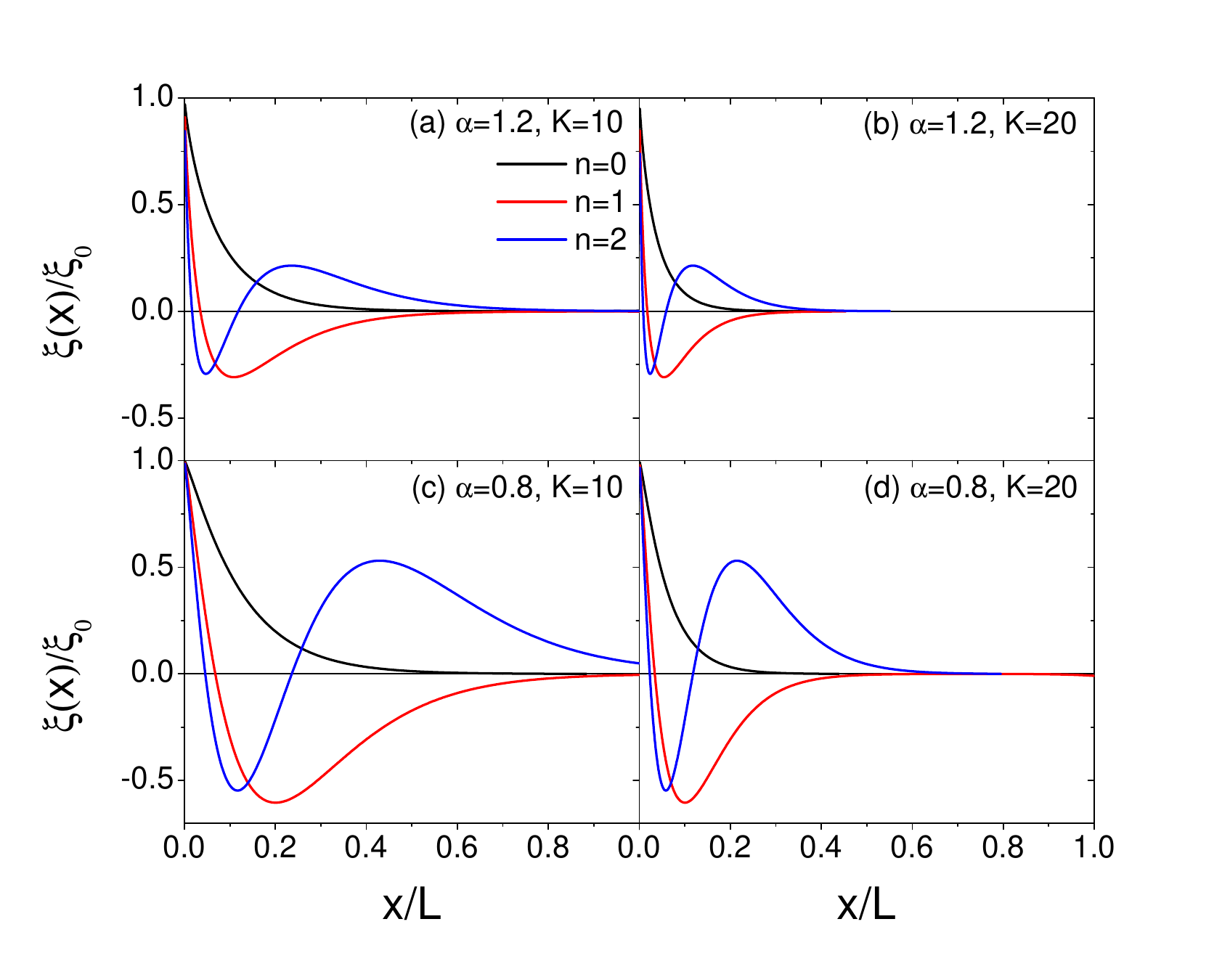}
\caption{Normalized free-surface profiles of the first three edge-wave modes for
power-law beaches: (a,b) $\alpha=1.2$ and (c,d) $\alpha=0.8$, at
$K=10$ and $20$, respectively. Black, red, and blue curves correspond
to $n=0,1,2$ and are normalized by $\xi(0)$. Increasing $K$ enhances
shoreline localization, while the concave profile ($\alpha=0.8$)
supports broader modes than the convex profile ($\alpha=1.2$).}
\label{fig5}
\end{figure*}

\subsection{Eigenfunction structure and offshore localization}

Figure~\ref{fig5} shows the normalized free-surface elevation profiles
of the first three modes for $\alpha=0.8$ and $1.2$, at $K=10$ and
$20$. The fundamental mode is nodeless, whereas the $n=1$ and $n=2$
modes have one and two zero crossings, respectively. The first-order
linear formulation remains regular at these nodes, and the node count
is used only to identify the modal branch rather than to modify the
integration procedure.

The large-$K$ scaling also provides a natural quantitative measure of
the cross-shore extent of a mode. For the $n$th mode, the outer turning
point is
\begin{equation}
\widetilde{x}_{t,n}
=
\frac{\rho_{t,n}}{K}
=
\frac{\eta_n^{1/\alpha}}{K}.
\label{eq:physical_turning_point}
\end{equation}
Thus, for fixed $\alpha$ and $n$, the width of the oscillatory
near-shore region decreases as $K^{-1}$. This is directly visible in
Fig.~\ref{fig5}: increasing $K$ from $10$ to $20$ approximately halves
the cross-shore scale of the modal structure.

The same measure quantifies the difference between concave and convex
beaches. At $K=10$, the estimated turning-point positions for
$n=0,1,$ and $2$ are
\begin{align}
\widetilde{x}_{t,n}
&\approx
(0.095,\,0.243,\,0.392),
&&
\alpha=1.2,
\nonumber\\
\widetilde{x}_{t,n}
&\approx
(0.106,\,0.370,\,0.633),
&&
\alpha=0.8.
\label{eq:turning_point_examples}
\end{align}
The corresponding ratios of the concave-beach to convex-beach
turning-point positions are approximately
\[
1.12,\qquad 1.52,\qquad 1.61
\]
for $n=0,1,$ and $2$, respectively. Thus, the statement that the
concave profile supports broader modal structures is not merely a
visual observation from the eigenfunctions: for the higher modes shown
here, the oscillatory region extends roughly $50$--$60\%$ farther
offshore than for the convex profile at the same $K$. At $K=20$ the
absolute turning-point positions are reduced by a factor of two, while
these relative differences remain unchanged in the large-$K$
description.

The turning point should not be confused with a node of the
eigenfunction. It marks the transition from the oscillatory near-shore
region to the evanescent offshore tail and therefore provides a
physically meaningful measure of modal confinement. The quantitative
turning-point comparison explains the systematically broader
eigenfunctions and longer offshore tails observed for the concave
power-law beach.

\begin{figure}
  \centering
  \includegraphics[width=8.6cm]{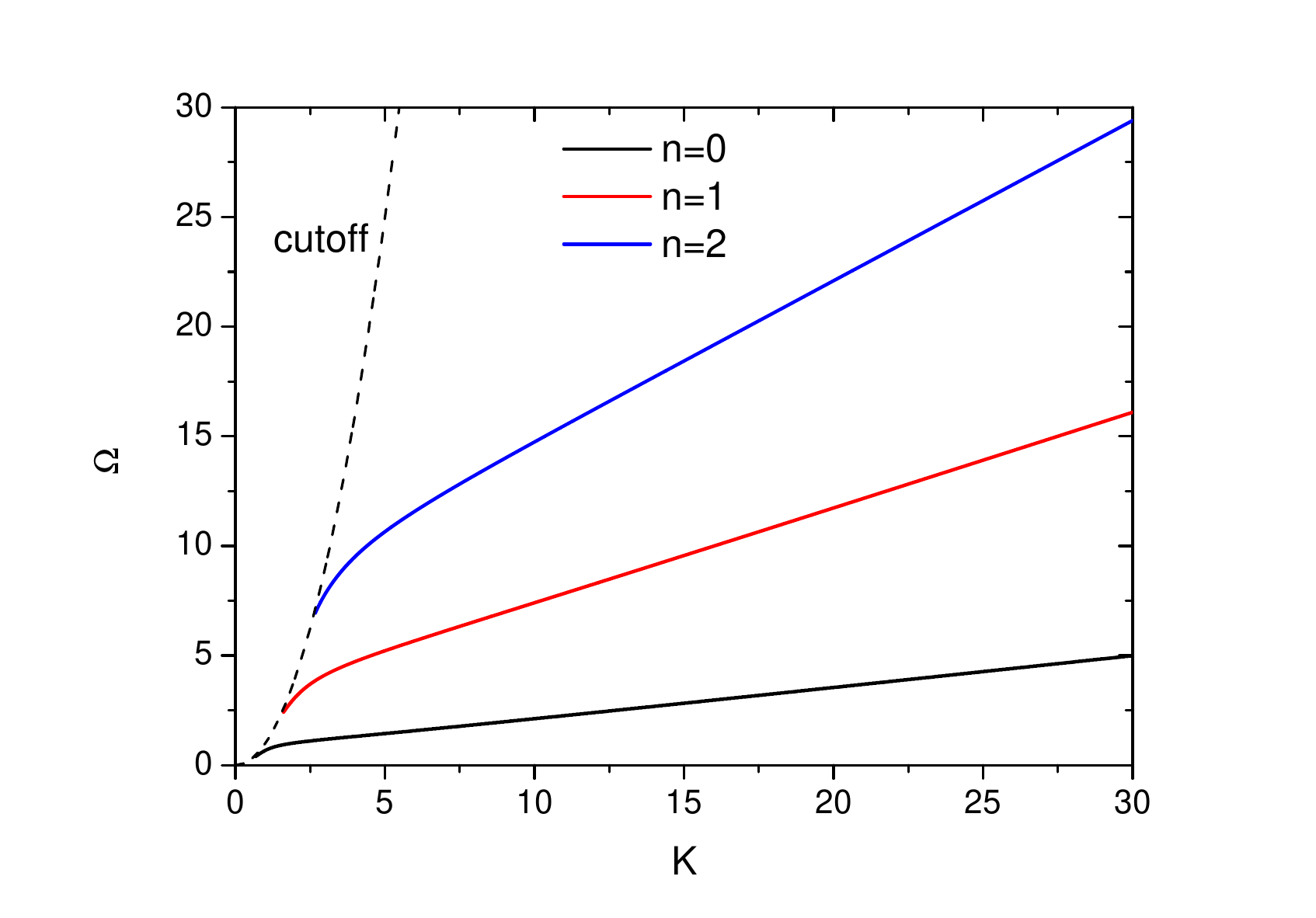}
  \caption{Dispersion relations of the first three edge-wave modes for
the hyperbolic-tangent bathymetry with $b=4$. Black, red, and blue
curves correspond to $n=0,1,2$, respectively; the dashed curve denotes
the shelf cutoff $\Omega=K^2$.}
\label{fig6}
\end{figure}

\section{Application to a non-power-law bathymetry}
\label{sec:tanh}

We finally consider a smooth non-power-law bathymetry to examine how
the edge wave spectrum reflects the distinction between local shoreline
geometry and the global shape of the beach. This provides a more
stringent test than simply demonstrating that the numerical formulation
can accommodate a different functional form. In particular, the
S-shaped hyperbolic-tangent profile considered below is locally linear
at the shoreline, but its slope varies substantially offshore and its
curvature changes sign within the beach. It therefore allows us to test
whether strongly localized modes are governed primarily by the local
shoreline slope, while more weakly confined modes retain sensitivity to
the full bathymetric profile.

We consider the hyperbolic-tangent profile shown in
Fig.~\ref{fig1}(c),
\begin{equation}
H(\widetilde{x})
=
\frac{1}{2}
\left\{
1+
\frac{
\tanh\left[
b\left(\widetilde{x}-\frac{1}{2}\right)
\right]
}{
\tanh\left(\frac{b}{2}\right)
}
\right\},
\qquad
0\leq\widetilde{x}\leq1,
\label{eq:tanh_H}
\end{equation}
with $H=1$ for $\widetilde{x}\geq1$. This normalization gives
$H(0)=0$ and $H(1)=1$, while the parameter $b$ controls the sharpness
of the transition between the shallow near-shore region and the
offshore shelf. Although the profile is monotonic, its curvature
changes sign at $\widetilde{x}=1/2$, producing the characteristic
S-shaped geometry. Unlike the power-law profiles considered in
Sec.~\ref{sec:power_law}, it is not self-similar under the scaling
$\rho=K\widetilde{x}$; consequently, its spectrum need not be described
by a single global power-law exponent.

Figure~\ref{fig6} shows the dispersion relations of the first three
edge wave modes for $b=4$. Each branch lies below the shelf cutoff
$\Omega=K^2$ and approaches this boundary at its cutoff. The branches
are ordered by mode number, with the nodeless fundamental mode $n=0$
lying below the $n=1$ and $n=2$ branches.

The large-$K$ behavior can nevertheless be inferred from the local
shoreline geometry. Expanding Eq.~\eqref{eq:tanh_H} about
$\widetilde{x}=0$ gives
\begin{equation}
H(\widetilde{x})
\sim
s_0\widetilde{x},
\qquad
\widetilde{x}\to0,
\label{eq:tanh_nearshore}
\end{equation}
where
\begin{equation}
s_0
=
\left.
\frac{dH}{d\widetilde{x}}
\right|_{\widetilde{x}=0}
=
\frac{b}{2\tanh(b/2)}
\operatorname{sech}^2\left(\frac{b}{2}\right).
\label{eq:tanh_shore_slope}
\end{equation}
For $b=4$, $s_0\simeq0.146574$. As $K$ increases, the edge wave
eigenfunctions become progressively localized within a cross-shore
region of width $O(K^{-1})$ near the shoreline. They therefore sample
an increasingly small portion of the bathymetry, over which
Eq.~\eqref{eq:tanh_nearshore} becomes asymptotically accurate.
Accordingly, the dispersion relation should approach that of a plane
beach having the same local dimensionless slope,
\begin{equation}
\Omega_n
\sim
(2n+1)s_0K,
\qquad
K\to\infty.
\label{eq:tanh_asymptotic}
\end{equation}
Here, as in Sec.~\ref{sec:power_law}, the formal limit $K\to\infty$
is understood physically subject to the shallow water restriction
discussed in Sec.~\ref{sec:model}.

The numerical results confirm this local-slope prediction. Linear fits
to the dispersion curves over $15<K<30$ give slopes $0.1447$,
$0.4357$, and $0.7310$ for $n=0$, $1$, and $2$, respectively, compared
with
\[
(2n+1)s_0
=
0.1466,\quad 0.4397,\quad 0.7329.
\]
The corresponding relative deviations are approximately $1.3\%$,
$0.9\%$, and $0.3\%$. Thus, despite the strongly nonuniform offshore
geometry and the change in curvature of the profile, the large-$K$
spectrum is determined to high accuracy by the local shoreline slope.

At smaller $K$, by contrast, the modes are less strongly confined and
extend sufficiently far offshore to sample the variation of slope and
the change in curvature of the full S-shaped profile. Their dispersion
relations can therefore no longer be inferred from $s_0$ alone. The
hyperbolic-tangent example thus illustrates a crossover from
\emph{local shoreline control} at large $K$ to \emph{global
bathymetric control} at smaller $K$. In addition to demonstrating that
the invariant imbedding formulation applies readily to non-power-law
profiles for which no closed-form solution is available, this example
shows how the spatial localization of an edge wave determines the
portion of the bathymetry that controls its spectrum.

\section{Conclusion}
\label{sec:conclusion}

We have developed an invariant imbedding formulation for edge waves
propagating along a straight shoreline over a general one-dimensional
bathymetry. Introducing the Riccati variable
$Y=gh\xi'/\xi$ converts the shallow water wave equation into a
first-order initial value problem. The universal near-shore asymptotic
behavior $Y(x)\sim-\omega^2x$ provides a natural initial condition,
while matching to the exponentially decaying solution on a uniform
offshore shelf yields a scalar eigenvalue condition. For higher-order
modes, the equivalent first-order linear system for $\xi$ and
$q=gh\xi'$ avoids the poles of the Riccati variable at the nodes of
the eigenfunctions and allows multiple modal branches to be determined
systematically.

The formulation was validated against classical results for plane,
concave exponential, and convex exponential beaches. For a plane beach
joined to a uniform shelf, the numerical spectra are indistinguishable
from the exact finite-shelf solutions. Excellent agreement was also
obtained with analytical results for exponential profiles extending
indefinitely offshore. The deviations observed near cutoff for the
convex exponential profile arise because weakly confined modes extend
far enough offshore to sense the replacement of the exponentially
increasing depth by a constant-depth shelf.

For power-law beaches,
$H(\widetilde{x})=\widetilde{x}^{\alpha}$ with $0<\alpha<2$, the
large-$K$ spectrum has the asymptotic form
\[
    \Omega_n\sim\eta_n K^{2-\alpha},
\]
where $\eta_n$ is the $n$th eigenvalue of the limiting scaled
half-line problem. A WKB analysis adapted to the singular shoreline
provides the approximation $\eta_n^{\rm WKB}$ through the modified
quantization condition
\[
    \int_0^{\rho_t} k(\rho)\,d\rho
    =
    \pi
    \left[
        n+\frac{1}{2(2-\alpha)}
    \right].
\]
The shoreline contribution is therefore not a universal Maslov
correction but depends explicitly on the local bathymetric exponent.
For $\alpha=1$, the conventional $n+1/2$ shift is recovered,
and the WKB result coincides with the exact scaled eigenvalue;
the resulting large-$K$ relation is the exact classical dispersion
relation for an indefinitely extending plane beach. For general $\alpha$, the WKB estimates agree closely with
the numerical large-$K$ limits, with the accuracy improving rapidly
with increasing mode number.

The eigenfunctions provide a complementary spatial interpretation of
the spectral behavior. The mode indexed by $n$ has $n$ zero crossings,
and in the large-$K$ regime its outer turning point satisfies
\[
    \widetilde{x}_{t,n}
    =
    \frac{\eta_n^{1/\alpha}}{K}.
\]
Thus, the characteristic offshore extent of each mode decreases as
$K^{-1}$. At fixed $K$, concave power-law beaches support broader
modal structures than convex beaches, as quantified by their larger
turning-point positions. The limit $\alpha\to2^{-}$ is singular: the
near-shore phase diverges logarithmically at $\alpha=2$ and
algebraically for $\alpha>2$. Accordingly, the regular shoreline class
with finite, nonzero surface displacement considered here is restricted
to $0<\alpha<2$.

Application to an S-shaped hyperbolic-tangent bathymetry further
demonstrates that the method is not restricted to analytically solvable
or self-similar profiles. Because this profile is locally linear at the
shoreline but changes curvature farther offshore, it also illustrates
the crossover between local and global bathymetric control. At large
$K$, the modes are strongly confined near the shoreline and the
dispersion slopes approach those determined by the local shoreline
gradient. At smaller $K$, the eigenfunctions extend farther offshore
and become sensitive to the full bathymetric profile. The present
formulation therefore provides a simple and versatile framework for
calculating edge-wave spectra and eigenfunctions over smooth
bathymetries with general variations in slope and curvature.

The bathymetric dependence identified here may also have implications
for morphodynamic processes involving edge waves. At fixed alongshore
wavenumber, changes in beach geometry modify both the modal frequency
and the cross-shore extent of the wave field. The broader structures
supported by concave profiles may therefore influence wave-induced
currents and sediment transport over a wider cross-shore region,
whereas convex profiles concentrate the modal structure closer to the
shoreline. Conversely, at a prescribed forcing frequency,
bathymetry-dependent dispersion selects different alongshore
wavenumbers and hence different characteristic alongshore length
scales. These effects provide a possible mechanism by which beach
geometry can influence the spatial scales of rhythmic nearshore
features such as bars and cusps. Quantitative prediction of such
morphodynamic evolution would require coupling the present wave theory
to current and sediment-transport dynamics.

Natural extensions include random bathymetric fluctuations superposed
on a smooth background and cross-shore-dependent alongshore currents.
The invariant imbedding formulation is well suited to both problems:
bathymetric disorder can be incorporated directly into the evolution
equations, while weak currents can be included through the local
intrinsic frequency $\omega-k_yU(x)$ together with the associated
shear terms. These extensions would enable systematic studies of
disorder-induced attenuation and localization and of the interplay
between bathymetric and flow nonuniformities in controlling edge wave
dispersion, trapping, and modal structure. A particularly interesting
direction concerns stronger currents for which
$\omega-k_yU(x)$ becomes small or changes sign within the cross-shore
domain. Such regimes may involve critical levels and qualitatively new
wave behavior and provide a natural subject for further investigation.

\section*{Funding}
National Research Foundation of Korea (RS-2025-16071339).

\section*{Disclosures}
The author declares no conflicts of interest.

\section*{Data availability}

The data supporting the findings of this study are available from the author upon reasonable request.

\appendix

\section{Derivation of the singular-endpoint WKB quantization condition}
\label{app:wkb}

In this appendix, we derive the exponent-dependent shoreline phase
correction appearing in the WKB quantization condition for a power-law
beach. Using the dimensionless variables introduced in the main text,
we consider
\begin{equation}
H(\widetilde{x})=\widetilde{x}^{\alpha},
\qquad
0<\alpha<2.
\end{equation}
The edge-wave equation is
\begin{equation}
\frac{d}{d\widetilde{x}}
\left(
\widetilde{x}^{\alpha}
\frac{d\xi}{d\widetilde{x}}
\right)
+
\left(
\Omega-K^2\widetilde{x}^{\alpha}
\right)\xi
=0.
\label{app:eq:power_law_equation}
\end{equation}
Introducing the scaled coordinate and eigenvalue
\begin{equation}
\rho=K\widetilde{x},
\qquad
\eta=\frac{\Omega}{K^{2-\alpha}},
\label{app:eq:scaled_variables}
\end{equation}
reduces Eq.~\eqref{app:eq:power_law_equation} to
\begin{equation}
\frac{d}{d\rho}
\left(
\rho^\alpha\frac{d\xi}{d\rho}
\right)
+
\left(
\eta-\rho^\alpha
\right)\xi
=0.
\label{app:eq:scaled_equation}
\end{equation}
The shelf junction at \(\widetilde{x}=1\) is mapped to \(\rho=K\).
Thus, as \(K\to\infty\), the junction recedes to infinity and
Eq.~\eqref{app:eq:scaled_equation} defines an eigenvalue problem on the
half-line \(0<\rho<\infty\), subject to regularity at \(\rho=0\) and
exponential decay as \(\rho\to\infty\).

The solution is oscillatory where \(\eta>\rho^\alpha\), with the outer
turning point located at
\begin{equation}
\rho_t=\eta^{1/\alpha}.
\label{app:eq:turning_point}
\end{equation}
Away from the singular shoreline endpoint, the local WKB wavenumber is
\begin{equation}
k(\rho)
=
\left(
\frac{\eta-\rho^\alpha}{\rho^\alpha}
\right)^{1/2}
=
\left(
\eta\rho^{-\alpha}-1
\right)^{1/2}.
\label{app:eq:wkb_wavenumber}
\end{equation}
Because \(\rho=0\) is a singular endpoint, its phase contribution
cannot be represented by the usual constant endpoint correction. It
must instead be obtained by matching the WKB solution to the regular
near-shore solution.

In the near-shore region \(\rho\ll\rho_t\), the term \(\rho^\alpha\)
in Eq.~\eqref{app:eq:scaled_equation} is negligible relative to
\(\eta\), and the leading equation becomes
\begin{equation}
\frac{d}{d\rho}
\left(
\rho^\alpha\frac{d\xi}{d\rho}
\right)
+
\eta\xi
=0,
\label{app:eq:nearshore_equation}
\end{equation}
or, equivalently,
\begin{equation}
\xi''
+
\frac{\alpha}{\rho}\xi'
+
\eta\rho^{-\alpha}\xi
=0.
\label{app:eq:nearshore_expanded}
\end{equation}
We introduce
\begin{equation}
\gamma=\frac{2-\alpha}{2},
\qquad
z=\frac{\sqrt{\eta}}{\gamma}\rho^\gamma
=
\frac{2\sqrt{\eta}}{2-\alpha}
\rho^{(2-\alpha)/2},
\label{app:eq:bessel_variable}
\end{equation}
and define
\begin{equation}
\nu=\frac{\alpha-1}{2-\alpha}.
\label{app:eq:bessel_order}
\end{equation}
Up to an arbitrary normalization, the solution having a finite,
nonzero shoreline value and satisfying the regular shoreline-flux
condition is
\begin{equation}
\xi_{\mathrm{reg}}(\rho)
=
\rho^{(1-\alpha)/2}J_\nu(z),
\label{app:eq:regular_bessel_solution}
\end{equation}
where \(J_\nu\) is the Bessel function of the first kind. Indeed, using
\begin{equation}
J_\nu(z)
\sim
\frac{1}{\Gamma(\nu+1)}
\left(
\frac{z}{2}
\right)^\nu,
\qquad
z\to0,
\end{equation}
we find
\begin{equation}
\rho^{(1-\alpha)/2}z^\nu
\propto
\rho^{(1-\alpha)/2+\gamma\nu}
=
\rho^0.
\end{equation}
For \(\alpha<1\), the second independent solution is also finite but
vanishes at the shoreline and carries a nonzero limiting flux; it
therefore does not belong to the regular finite, nonzero shoreline
class adopted here.

In an overlap region satisfying \(z\gg1\) and
\(\rho\ll\rho_t\), the large-argument asymptotic form of the Bessel
function gives
\begin{equation}
J_\nu(z)
\sim
\left(
\frac{2}{\pi z}
\right)^{1/2}
\cos\left(
z-\frac{\pi\nu}{2}-\frac{\pi}{4}
\right).
\end{equation}
Suppressing the slowly varying amplitude, the regular shoreline
solution therefore has the phase
\begin{equation}
\xi_{\mathrm{reg}}(\rho)
\propto
\cos\left(
z-\frac{\pi\nu}{2}-\frac{\pi}{4}
\right).
\label{app:eq:shoreline_phase}
\end{equation}
The variable \(z\) is precisely the leading near-shore phase integral:
\begin{equation}
z
=
\int_0^\rho
\sqrt{\eta}\,s^{-\alpha/2}\,ds
=
\int_0^\rho
\left(
\frac{\eta}{s^\alpha}
\right)^{1/2}ds.
\label{app:eq:nearshore_phase_integral}
\end{equation}

We next consider the WKB solution selected by exponential decay beyond
the outer turning point. In the oscillatory region
\(0<\rho<\rho_t\), the standard turning-point connection formula gives
\begin{equation}
\xi_{\mathrm{WKB}}(\rho)
\propto
A(\rho)
\cos\left[
\int_\rho^{\rho_t}k(s)\,ds-\frac{\pi}{4}
\right],
\label{app:eq:turning_point_solution}
\end{equation}
where the WKB amplitude may be written as
\begin{equation}
A(\rho)
=
\left[
\rho^\alpha k(\rho)
\right]^{-1/2}.
\end{equation}
Defining the total phase integral
\begin{equation}
I(\eta)
=
\int_0^{\rho_t}k(\rho)\,d\rho,
\label{app:eq:total_phase}
\end{equation}
we rewrite Eq.~\eqref{app:eq:turning_point_solution} as
\begin{equation}
\xi_{\mathrm{WKB}}(\rho)
\propto
A(\rho)
\cos\left[
I(\eta)
-
\int_0^\rho k(s)\,ds
-
\frac{\pi}{4}
\right].
\label{app:eq:wkb_nearshore_form}
\end{equation}
In the overlap region, the term \(-1\) in
\(k^2(s)=\eta s^{-\alpha}-1\) is negligible, so that
\begin{equation}
\int_0^\rho k(s)\,ds\sim z.
\end{equation}
Because the overall sign of an eigenfunction is arbitrary, the two
cosine phases may differ by an integer multiple of \(\pi\).
Consequently, phase matching yields
\begin{equation}
I(\eta)
=
\pi n+\frac{\pi\nu}{2}+\frac{\pi}{2},
\qquad
n=0,1,2,\cdots.
\label{app:eq:phase_matching}
\end{equation}
Since
\begin{equation}
\frac{\nu+1}{2}
=
\frac{1}{2(2-\alpha)},
\end{equation}
the singular-endpoint WKB quantization condition becomes
\begin{equation}
\int_0^{\rho_t}
\left(
\frac{\eta-\rho^\alpha}{\rho^\alpha}
\right)^{1/2}d\rho
=
\pi
\left[
n+\frac{1}{2(2-\alpha)}
\right].
\label{app:eq:wkb_quantization}
\end{equation}
Unlike the conventional Bohr--Sommerfeld rule, the shoreline phase
contribution therefore depends explicitly on the power-law exponent
\(\alpha\).

The phase integral can be evaluated explicitly. Setting
\(\rho=\rho_tu=\eta^{1/\alpha}u\), we obtain
\begin{align}
I(\eta)
&=
\int_0^{\rho_t}
\left(
\eta\rho^{-\alpha}-1
\right)^{1/2}d\rho
\nonumber\\
&=
\eta^{1/\alpha}
\int_0^1
\left(
u^{-\alpha}-1
\right)^{1/2}du
\nonumber\\
&=
\eta^{1/\alpha}C_\alpha,
\label{app:eq:phase_evaluated}
\end{align}
where
\begin{equation}
C_\alpha
=
\int_0^1
\left(
u^{-\alpha}-1
\right)^{1/2}du.
\label{app:eq:C_integral}
\end{equation}
Since the integrand behaves as \(u^{-\alpha/2}\) near \(u=0\), this
integral converges if and only if \(0<\alpha<2\). In terms of the Euler
beta and gamma functions,
\begin{align}
C_\alpha
&=
\frac{1}{\alpha}
B\left(
\frac{1}{\alpha}-\frac{1}{2},
\frac{3}{2}
\right)
\nonumber\\
&=
\frac{\sqrt{\pi}}{2\alpha}
\frac{
\Gamma\left(
\dfrac{1}{\alpha}-\dfrac{1}{2}
\right)
}{
\Gamma\left(
\dfrac{1}{\alpha}+1
\right)
}.
\label{app:eq:C_beta}
\end{align}

Combining Eqs.~\eqref{app:eq:wkb_quantization} and
\eqref{app:eq:phase_evaluated} gives the WKB estimate
\begin{equation}
\eta_n^{\mathrm{WKB}}
=
\left\{
\frac{
\pi\left[
n+\frac{1}{2(2-\alpha)}
\right]
}{
C_\alpha
}
\right\}^{\alpha}.
\label{app:eq:eta_wkb}
\end{equation}
The exact eigenvalues \(\eta_n\) of the scaled half-line problem
determine the leading large-\(K\) dispersion relation,
\begin{equation}
\Omega_n(K)
\sim
\eta_n K^{2-\alpha},
\qquad
K\to\infty,
\label{app:eq:omega_scaling}
\end{equation}
with \(\eta_n\) approximated by
\(\eta_n^{\mathrm{WKB}}\). Within the WKB approximation, this gives
\begin{equation}
\Omega_n(K)
\sim
\left\{
\frac{
\pi\left[
n+\frac{1}{2(2-\alpha)}
\right]
}{
C_\alpha
}
\right\}^{\alpha}
K^{2-\alpha}.
\label{app:eq:omega_wkb}
\end{equation}

The limit \(K\to\infty\) removes the influence of the offshore shelf
and establishes the scaled half-line eigenvalue problem. By contrast,
the WKB estimate of its eigenvalues is formally expected to become
increasingly accurate as \(n\) increases. As demonstrated in the main
text, it nevertheless provides a good approximation even for the
lowest few modes.

For a plane beach, \(\alpha=1\), one has
\begin{equation}
C_1=\frac{\pi}{2},
\qquad
\frac{1}{2(2-\alpha)}=\frac{1}{2}.
\end{equation}
Equation~\eqref{app:eq:eta_wkb} then gives
\begin{equation}
\eta_n^{\mathrm{WKB}}
=
\frac{\pi(n+1/2)}{\pi/2}
=
2n+1,
\end{equation}
and hence
\begin{equation}
    \Omega_n(K)\sim(2n+1)K,
    \qquad K\to\infty.
\end{equation}
For an indefinitely extending plane beach, the same relation holds
exactly and coincides with the classical dispersion relation. The
usual \(n+1/2\) phase shift is therefore recovered for
\(\alpha=1\), whereas a general power-law beach produces the
exponent-dependent correction \(1/[2(2-\alpha)]\).

The restriction \(0<\alpha<2\) also has a direct WKB interpretation.
The leading near-shore phase integral
\begin{equation}
\int_0^\rho s^{-\alpha/2}\,ds
\end{equation}
is finite only for \(\alpha<2\). As \(\alpha\to2^{-}\), both
\(C_\alpha\) and the shoreline phase correction diverge. At the
marginal value \(\alpha=2\), the phase accumulation is logarithmic,
\begin{equation}
\int^\rho\frac{ds}{s}\sim\ln\rho,
\end{equation}
whereas for \(\alpha>2\) it diverges algebraically as the shoreline is
approached. The shoreline then accumulates an infinite phase and no
longer supplies the finite endpoint contribution required by the
regular trapped-mode class considered here.

\nocite{*}
\bibliography{edge}

\end{document}